\documentclass[11pt,a4paper]{article}
\usepackage[T1]{fontenc}
\usepackage[utf8]{inputenc}
\usepackage[margin=2.4cm]{geometry}
\usepackage{amsmath,amssymb}
\usepackage{graphicx}
\usepackage{booktabs}
\usepackage{tikz}
\definecolor{cvmA}{RGB}{120,170,230}
\definecolor{cvmB}{RGB}{245,180,110}
\usepackage[colorlinks=true,linkcolor=blue,citecolor=blue,urlcolor=blue]{hyperref}

\newcommand{\tr}{\operatorname{tr}}
\newcommand{\tX}{\tilde X}

\title{Closed-form ring cluster variation method on planar lattices
and its extension to rings of two kinds and to three dimensions:
a simple and fast replacement for the pair approximation}

\author{E.~V.~Votyakov\thanks{E-mail: \texttt{karaul@gmail.com}}\\
\small Independent Researcher}
\date{}

\begin{document}
\maketitle

\begin{abstract}
The cluster variation method with the smallest closed cluster as the basic
one---the hexagon on the honeycomb lattice, the $2\times2$ plaquette on the
square lattice, the triangle on the triangular lattice---is solved in
closed form for the Ising model in a field. The equilibrium probability of
the basic cluster is a product of pair factors around the ring, so that the
cluster behaves as a periodic chain with a $2\times2$ transfer matrix. One
relation between the two diagonal pair factors is the same for all three
lattices; the remaining unknown obeys a linear equation for the square and
triangular lattices and a quadratic one for the honeycomb lattice. Inside the binodal, below a temperature
$\tau_g\approx0.75\,T_c$, the equations have no solution with positive
probabilities; the boundary of this region is explicit. The area of the loop
of the isotherm passes through a maximum just above $\tau_g$ and then
decreases, whereas in the pair (quasi-chemical) approximation it grows
monotonically on cooling. On the square lattice the solution reproduces the
exact low-temperature series for the free energy and the magnetization
at least through the order $e^{-16J/kT}$. Since the method is generalized belief
propagation with elementary loops as regions, this gives an explicit
loop-level fixed point and the explicit domain where none with positive
beliefs exists. The construction extends to the kagome and square--octagon
lattices, where a bond carries two pair factors, one per adjacent ring
($T_c$ off by $6.3$ and $5.7\%$ against $35$ and $27\%$ for the pair
approximation), and to the cube,
tetrahedron and adamantane cage in three dimensions ($T_c$ within
$1$--$2.3\%$). Everywhere the cost stays close to that of the pair
approximation and the error is three to six times smaller. Open-source
Python packages reproduce all numbers and figures in seconds.
\end{abstract}

\section{Introduction}

The cluster variation method (CVM) of Kikuchi~\cite{Kikuchi1951} is a
hierarchy of approximations for lattice models in which the entropy is
written through the probabilities of a chosen basic cluster and of its
subclusters. The first two members of the hierarchy are the mean-field and
the pair (Bethe, quasi-chemical) approximations; larger clusters bring in
the correlations that are transmitted around closed loops of the lattice.
A general algorithm for rectangular clusters $m\times n$ on the square
lattice was given in~\cite{VT2022}. For the smallest closed clusters of the
three regular planar lattices a parametric algebraic solution was found
in~\cite{VT2023alg}, and its behaviour inside the binodal was analysed
in~\cite{VT2023meta}: below a certain temperature there is a range of
densities in which the equations have no solution with positive
probabilities.

The CVM has a second life outside lattice statistics. Its stationarity
conditions coincide with the fixed-point equations of generalized belief
propagation (GBP)~\cite{Yedidia2005,Pelizzola2005}. In recent years belief
propagation has become a tool for the approximate contraction of tensor
networks~\cite{AlkabetzArad2021}; corrections that account for
loops~\cite{Evenbly2024} and, most recently, GBP with overlapping regions
of the network~\cite{Tindall2026} are being developed. For this audience a
case in which the loop-level fixed point is known explicitly, together with
the exact place where it ceases to exist, is a useful reference.

The practical point of this paper is the simplicity of the result.
Kikuchi's formulation~\cite{Kikuchi1951} and the later work reviewed
in~\cite{Pelizzola2005} operate with the full set of cluster variables and
lead to a system of coupled nonlinear equations that is solved separately,
and as a rule numerically, for each lattice and each cluster. The solution
given below is one relation common to all lattices, Eq.~\eqref{eq:kappa},
plus one linear or quadratic equation. This is only slightly more than the
pair (quasi-chemical) approximation requires; the pair approximation is
in fact the limit of an infinitely long ring in the same formulas
(Sec.~\ref{sec:qca}), and the two differ by a single explicit function. Yet the accuracy is markedly higher:
the critical temperature is off by $6$--$7\%$ instead of $17$--$26\%$
(Table~\ref{tab:tc}), and on the square lattice the low-temperature
behaviour is exact to high order (Sec.~\ref{sec:loop}). The pair
approximation is the standard closed-form tool in the theory of adsorption
and of surface processes, where the lattice gas on a crystal face with
$z=3$, $4$ or $6$ is the basic model~\cite{FowlerGuggenheim,Tovbin1991}.
Wherever it is used there, the ring solution can be used in its place at
practically the same cost. For the honeycomb lattice, where before~\cite{VT2023alg} the
hexagon approximation was available only numerically
(see~\cite{VT2023alg} for references) and where~\cite{VT2023alg} used a
separate parametrization, the explicit solution along the isotherm is
derived here for the first time.

Why so simple a result was not used for so long deserves a remark. Kikuchi
introduced the square approximation in 1951~\cite{Kikuchi1951} together with
a general combinatorial formalism, and the later development of the method
went towards still more general and more elaborate algebra: larger
clusters, systematic hierarchies, and iterative minimization
schemes~\cite{Pelizzola2005}. Along this line the equations for the
smallest closed cluster were always solved numerically, and the fact that
inside the binodal they lose the solution with positive probabilities
remained unnoticed until~\cite{VT2023meta}. In the applications, on the other
hand, only the pair approximation survived as a working tool: it is the
standard closed-form model in adsorption and surface
science~\cite{FowlerGuggenheim,Tovbin1991}, and its counterpart, the Bethe
approximation, is the default level of belief propagation and of
belief-propagation contraction of tensor
networks~\cite{Yedidia2005,AlkabetzArad2021}. The step from the pair to the
smallest ring was thus regarded either as a numerical problem or as a
special case of a heavy general theory. The present paper shows that it is
neither: it costs one linear or quadratic equation and reduces the error of
the critical temperature three- to fivefold. The same point, that the
plaquette and not the pair should be the baseline of loop-aware message
passing, is made for larger clusters and general solvers
in~\cite{VotyakovBulk}.

This paper has four aims.
\begin{enumerate}
\item To present the solution of~\cite{VT2023alg} in a form that is uniform
for the three lattices and makes its structure plain: the basic cluster is
a ring, and its probability is a matrix product around the ring
(Sec.~\ref{sec:ring}). In this form the honeycomb lattice, which
in~\cite{VT2023alg} required a separate parametrization, is solved along
the same line as the other two.
\item To characterise the region without solutions by a single thermodynamic
quantity, the area of the loop of the isotherm, and to show how it differs
from the pair approximation (Sec.~\ref{sec:loop}).
\item To show that the construction is not tied to the three regular
lattices: on the kagome and square--octagon lattices, where a bond
separates rings of two kinds,
and for polyhedral clusters in three dimensions it remains simple and fast,
with the same gain over the pair approximation
(Secs.~\ref{sec:kagome} and~\ref{sec:3d}).
\item To provide an open implementation, with an independent numerical check
of every formula (Sec.~\ref{sec:code}).
\end{enumerate}
The text refers to the journal articles for the original derivations and
does not repeat them.

\section{Model and the ring factorization}\label{sec:ring}

\begin{figure}[t]
\centering
\resizebox{\textwidth}{!}{\input{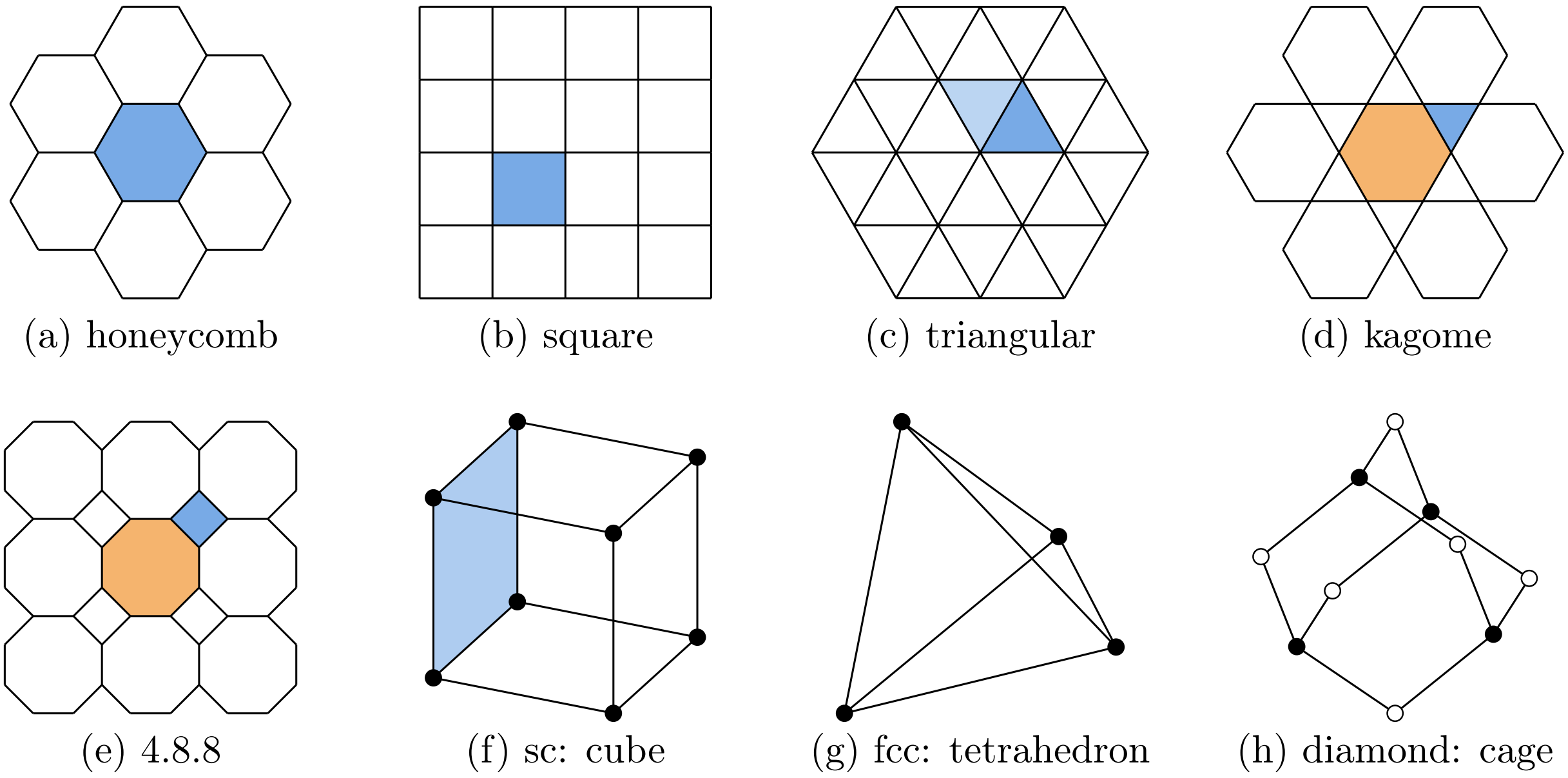}}
\caption{Lattices and basic clusters. (a)--(e) Planar lattices with the
basic rings shaded; on the triangular lattice both orientations of the
triangle are basic clusters, on the kagome and 4.8.8 lattices the rings are
of two kinds (blue: triangle, square; orange: hexagon, octagon). (f)--(h)
Basic clusters in three dimensions (Sec.~\ref{sec:3d}): the cube, with one
face shaded (the classes of the face are the unknowns); the tetrahedron; the
adamantane cage (black: the four bridgehead sites, white: the six others).}
\label{fig:lattices}
\end{figure}

\subsection{Functional}

We consider the Ising model $H=-J\sum_{\langle fg\rangle}\sigma_f\sigma_g
-h\sum_f\sigma_f$, $\sigma_f=\pm1$, on a lattice with coordination number
$z$. In lattice-gas language spin up is a particle ($A$) and spin down a
vacancy ($B$); the density is $\theta=(1+m)/2$. We write $K=\beta J$,
$a=e^{-2K}$, and denote by $x_i$ the site probabilities ($x_A=\theta$) and
by $y_{ij}$ the nearest-neighbour pair probabilities,
$y_{AA}+2y_{AB}+y_{BB}=1$.

The basic cluster is the elementary ring of the lattice with $n$ sites
(Fig.~\ref{fig:lattices}):
$n=6,4,3$ for $z=3,4,6$. Two rings overlap at most on a bond, so that the
CVM entropy per site is
\begin{equation}
 s=\frac{z}{n}\,S_n-\frac{z}{2}\,S_2+S_1,\qquad
 S_k=-\sum P_k\ln P_k ,
\label{eq:entropy}
\end{equation}
where $P_n$, $P_2=y$, $P_1=x$ are the probabilities of the ring, the pair
and the site. The free energy per site to be minimized over $P_n$ is
\begin{equation}
 \beta f=-\frac{z}{2}K\langle\sigma_f\sigma_g\rangle-\beta h\,m-s ,
 \qquad \langle\sigma_f\sigma_g\rangle=1-4y_{AB},\quad m=x_A-x_B .
\label{eq:functional}
\end{equation}

\subsection{The ring is a periodic chain}

Setting the variation of~\eqref{eq:functional} with respect to $P_n$ to zero
gives
\begin{equation}
 P_n(\sigma_1,\dots,\sigma_n)=\frac{1}{Z}\prod_{k=1}^{n}
 x(\sigma_k,\sigma_{k+1}),\qquad \sigma_{n+1}\equiv\sigma_1,\qquad
 Z=\tr X^n ,
\label{eq:product}
\end{equation}
with the symmetric $2\times2$ matrix $X$ of pair factors
\begin{equation}
 x(\sigma,\sigma')=\bigl[y_{\sigma\sigma'}e^{K\sigma\sigma'}\bigr]^{1/2}
 \bigl[x_\sigma x_{\sigma'}e^{-\beta h(\sigma+\sigma')}\bigr]^{-1/(2z)} .
\label{eq:pairfactor}
\end{equation}
Equation~\eqref{eq:product} is the factorization through effective pair
variables used in~\cite{VT2023alg}; written this way it says that the ring
is a one-dimensional periodic Ising chain whose transfer matrix $X$ has to
be found self-consistently. Transfer matrices are known in the CVM as
the limit in which the method becomes exact for strips of finite
width~\cite{Pelizzola2005}; there the matrix acts along the strip. Here it
acts around the basic cluster itself, and we are not aware of an earlier use
of this form for the plaquette-level approximation. Substituting~\eqref{eq:product}
into~\eqref{eq:functional} gives the free energy at the stationary point,
\begin{equation}
 \beta f=-\frac{z}{n}\ln\tr X^n .
\label{eq:fZ}
\end{equation}

The self-consistency condition is that the pair marginal
of~\eqref{eq:product} equals $y$,
\begin{equation}
 y_{\sigma\sigma'}=\frac{x(\sigma,\sigma')\,(X^{n-1})_{\sigma'\sigma}}{Z}.
\end{equation}
Only ratios matter, so we put $\tX=X/x_{AB}$,
\begin{equation}
 \tX=\begin{pmatrix}p&1\\1&q\end{pmatrix},\qquad
 p=\frac{x_{AA}}{x_{AB}},\quad q=\frac{x_{BB}}{x_{AB}} ,
\end{equation}
and introduce the parameter
\begin{equation}
 \gamma^{z}=\frac{x_A}{x_B}\,e^{-2\beta h} .
\label{eq:gamma}
\end{equation}
Dividing the $AA$ and $BB$ conditions by the $AB$ one and
using~\eqref{eq:pairfactor} we obtain two equations for $p$ and $q$ at
given $a$ and $\gamma$:
\begin{equation}
 a\gamma\,p\,(\tX^{n-1})_{AB}=(\tX^{n-1})_{AA},\qquad
 \frac{a}{\gamma}\,q\,(\tX^{n-1})_{AB}=(\tX^{n-1})_{BB}.
\label{eq:selfcons}
\end{equation}

\subsection{Solution}

By the Cayley--Hamilton theorem any power of a $2\times2$ matrix is a
combination of the matrix and the unit matrix,
\begin{equation}
 \tX^{k}=U_k\tX-D\,U_{k-1}\,I,\qquad U_{k+1}=T\,U_k-D\,U_{k-1},\quad
 U_0=0,\ U_1=1,
\end{equation}
where $T=p+q$ and $D=pq-1$ are the trace and the determinant of $\tX$.
With $k=n-1$, Eqs.~\eqref{eq:selfcons} become
\begin{equation}
 p\,(1-a\gamma)=q\,\Bigl(1-\frac{a}{\gamma}\Bigr)=\kappa,
 \qquad \kappa\equiv\frac{D\,U_{n-2}}{U_{n-1}} .
\label{eq:kappa}
\end{equation}
The first equality does not depend on the lattice: the ratio $u=p/q$ of the
diagonal pair factors is the same function of $a$ and $\gamma$ for all
rings, as was noticed for $z=4$ and $6$ in~\cite{VT2023alg}. The lattice
enters only through the scalar equation for $\kappa$. Let
\begin{equation}
 \mathcal A=1-a\gamma,\quad \mathcal B=1-\frac{a}{\gamma},\quad
 S=\mathcal A+\mathcal B=2-a\rho,\quad
 P=\mathcal A\mathcal B=1-a\rho+a^2,\quad \rho=\gamma+\frac1\gamma .
\end{equation}
The two parameters play different roles. The quantity $a=e^{-2\beta J}$ is
the external parameter: it is fixed by the temperature and is the same for
all densities. The quantity $\gamma$ is the running variable: at fixed $a$
one loops over $\gamma$ to trace the isotherm. By~\eqref{eq:kappa}, once
$\kappa$ is known, the pair factors are explicit functions of $a$ and
$\gamma$, of the same form for all $z$,
\begin{equation}
 p=\frac{\kappa}{1-a\gamma},\qquad q=\frac{\kappa\,\gamma}{\gamma-a}.
\label{eq:pq}
\end{equation}
The quantity $\kappa$ is also an explicit function of $a$ and $\gamma$, but
its form depends on $z$. Indeed, $T=\kappa S/P$, $D=\kappa^2/P-1$, and the
second equality in~\eqref{eq:kappa} gives
\begin{align}
 n=3\ (z=6):&\qquad \kappa^2=\frac{P}{1-S}=\frac{P}{a\rho-1},
 \label{eq:k3}\\[2pt]
 n=4\ (z=4):&\qquad \kappa^2=\frac{P\,(P+S)}{P+S-S^2}
 =\frac{P\,(a^2+3-2a\rho)}{a^2-(a\rho-1)^2},
 \label{eq:k4}\\[2pt]
 n=6\ (z=3):&\qquad c_2\kappa^4+c_1\kappa^2+c_0=0,
 \label{eq:k6}
\end{align}
with, for the hexagon ($\mathsf s=S/P$, $\mathsf c=1/P$),
\begin{equation}
 c_2=\mathsf s^4-\mathsf s^3\mathsf c-3\mathsf s^2\mathsf c
 +2\mathsf s\mathsf c^2+\mathsf c^2,\quad
 c_1=\mathsf s^3+3\mathsf s^2-4\mathsf s\mathsf c-2\mathsf c,\quad
 c_0=1+2\mathsf s .
\end{equation}
Since $c_0>0$, Eq.~\eqref{eq:k6} has exactly one positive root when
$c_2<0$, namely
\begin{equation}
 \kappa^2=\frac{-c_1-\sqrt{c_1^2-4c_2c_0}}{2c_2}.
\end{equation}

Substituting $\kappa$ into~\eqref{eq:pq} gives the final explicit form. It
is convenient to write it through the ratio and the product of the pair
factors, $u=p/q$ and $v=pq=\kappa^2/P$:
\begin{equation}
 p=\sqrt{u\,v},\qquad q=\sqrt{v/u},\qquad
 u=\frac{\gamma-a}{\gamma\,(1-a\gamma)}\quad\text{for all } z,
\label{eq:pquv}
\end{equation}
\begin{equation}
 v=\begin{cases}
 \dfrac{1}{a\rho-1}, & z=6,\\[10pt]
 \dfrac{a^2+3-2a\rho}{a^2-(a\rho-1)^2}, & z=4,\\[10pt]
 \dfrac{-c_1-\sqrt{c_1^2-4c_2c_0}}{2c_2\,P}, & z=3 .
 \end{cases}
\label{eq:v}
\end{equation}
For example, for the square lattice
\begin{equation}
 p=\Bigl[\frac{\gamma-a}{\gamma(1-a\gamma)}\cdot
 \frac{a^2+3-2a\rho}{a^2-(a\rho-1)^2}\Bigr]^{1/2},\qquad
 q=\Bigl[\frac{\gamma(1-a\gamma)}{\gamma-a}\cdot
 \frac{a^2+3-2a\rho}{a^2-(a\rho-1)^2}\Bigr]^{1/2},
 \qquad \rho=\gamma+\frac1\gamma .
\end{equation}
The variables $u$ and $v$ are those of~\cite{VT2023alg}, and the first two
lines of~\eqref{eq:v} are the expressions published there; the third line
gives the honeycomb lattice the same explicit parametrization by $\gamma$.

All observables follow from $p$ and $q$:
\begin{gather}
 y_{AB}=\frac1W,\quad y_{AA}=\frac{a\gamma\,p^2}{W},\quad
 y_{BB}=\frac{a\,q^2}{\gamma W},\quad
 W=2+a\gamma\,p^2+\frac{a\,q^2}{\gamma},
 \label{eq:pairs}\\
 x_A=y_{AA}+y_{AB},\qquad m=y_{AA}-y_{BB},\qquad
 \beta h=\frac12\ln\frac{x_A}{x_B}-\frac z2\ln\gamma ,
 \label{eq:field}\\
 \beta f=-\frac zn\Bigl\{\frac n2\ln\bigl[y_{AB}\,a^{1/2}
 (x_Ax_B)^{-1/z}\bigr]+\ln\bigl(\lambda_+^n+\lambda_-^n\bigr)\Bigr\},
 \qquad \lambda_\pm=\frac{T\pm\sqrt{T^2-4D}}{2}.
 \label{eq:free}
\end{gather}
An isotherm is traced by letting $\gamma$ run over $a<\gamma<1/a$;
$\gamma=1$ is the symmetric state $m=0$, and $\gamma\to1/\gamma$ exchanges
$A$ and $B$. The probability of any configuration of the ring is given
by~\eqref{eq:product} with $X\to\tX$.

\subsection{The pair approximation as the limit of a long ring}
\label{sec:qca}

Equations~\eqref{eq:product}--\eqref{eq:kappa} hold for a ring of any
length $n$; only the three values $n=3,4,6$ correspond to planar lattices.
The pair (quasi-chemical) approximation is the member $n\to\infty$ of the
same family. This is seen already in the entropy~\eqref{eq:entropy}: an
infinitely long ring is an open chain, whose entropy per site is
$S_n/n\to S_2-S_1$, so that
\begin{equation}
 s\;\to\; z\,(S_2-S_1)-\frac z2S_2+S_1=\frac z2S_2-(z-1)S_1 ,
\end{equation}
which is the Bethe entropy. In the solution, $U_k\propto\lambda_+^k$ for
large $k$, hence $\kappa=D\,U_{n-2}/U_{n-1}\to D/\lambda_+=\lambda_-$: the
quantity $\kappa$ becomes the smaller eigenvalue of $\tX$. The condition
$\det(\tX-\kappa I)=0$, i.e.\ $(p-\kappa)(q-\kappa)=1$, with~\eqref{eq:pq}
gives $\kappa^2=P/a^2$, that is
\begin{equation}
 v=\frac{1}{a^2}\qquad(n\to\infty),
\label{eq:vqca}
\end{equation}
with the same $u$ as in~\eqref{eq:pquv}. Then by~\eqref{eq:pairs}
\begin{equation}
 \frac{y_{AA}\,y_{BB}}{y_{AB}^2}=a^2v^2=\frac1{a^2}=e^{4\beta J},
\end{equation}
which is the quasi-chemical condition, and~\eqref{eq:field} turns into the
quasi-chemical isotherm,
$2\beta h=\tfrac z2\ln(y_{AA}/y_{BB})-(z-1)\ln(x_A/x_B)$, for any $z$.

Thus the whole difference between the pair approximation and the ring
approximation is contained in one function, $v(a,\gamma)$: it is the
constant $1/a^2$ when the closure of the ring is ignored, and it is given
by~\eqref{eq:v} when the ring is closed after $n$ steps. The approach to
the limit is fast: for $a=0.5$, $\gamma=1.3$ one finds $a^2v=1.186$ for
$n=4$, $1.0008$ for $n=8$ and $1.0000$ for $n=16$. The shorter the ring,
the larger the correction, in accordance with the fact that the deviation
of the pair approximation from the exact result grows from the honeycomb to
the triangular lattice (Table~\ref{tab:tc}).

\subsection{Critical point, binodal and the boundary of solutions}

\paragraph{Critical point.} The condition $d(\beta h)/dm=0$ at $\gamma=1$
gives $a_c=(5-\sqrt{17})/2$ for the square lattice (Kikuchi's
value~\cite{Kikuchi1951}), $a_c=3/5$ for the triangular lattice and
$a_c=0.288560$ for the honeycomb lattice~\cite{VT2023alg}; see
Table~\ref{tab:tc}. Temperatures are quoted below as
$\tau=T/T_c=\ln a_c/\ln a$.

\begin{figure}[t]
\centering
\includegraphics[width=0.95\textwidth]{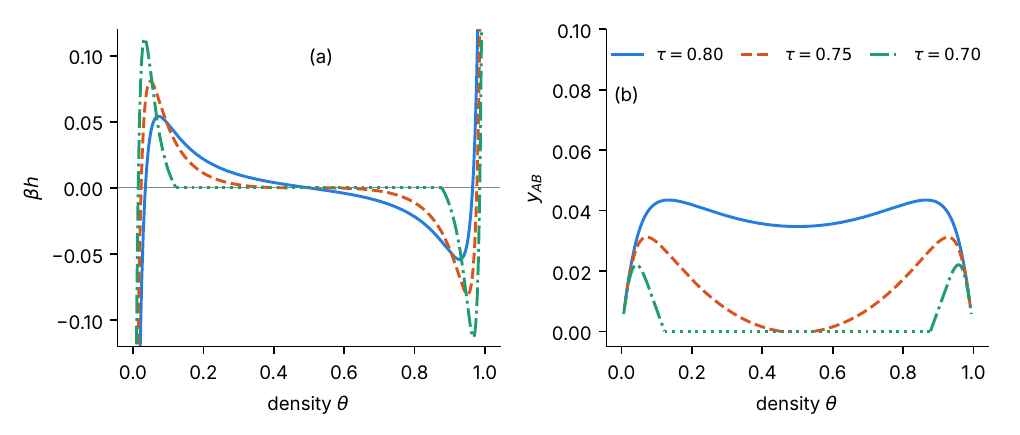}
\caption{Square lattice. (a) Isotherms $\beta h(\theta)$ and (b) the pair
probability $y_{AB}$ above ($\tau=0.80$), at ($\tau=0.75$) and below
($\tau=0.70$) the degeneracy temperature $\tau_g=0.7505$. Dotted segments:
the trivial state $y_{AB}=0$, $h=0$, which replaces the solution where it
does not exist.}
\label{fig:iso}
\end{figure}

\paragraph{Boundary of solutions.} A solution with positive probabilities
requires $\kappa^2>0$. It is lost when $\kappa\to\infty$, where
by~\eqref{eq:pairs} $y_{AB}\to0$:
\begin{equation}
 z=6:\ \ a\rho=1;\qquad
 z=4:\ \ a\rho=1-a;\qquad
 z=3:\ \ S^4-S^3-3S^2P+2SP+P^2=0 .
\label{eq:boundary}
\end{equation}
These conditions first have a root $\rho\ge2$ at $a_g=1/2,\ 1/3,\ 1/5$,
respectively, i.e.\ at the degeneracy temperatures of~\cite{VT2023meta}
(Table~\ref{tab:tc}). For $a<a_g$ there is no solution for
$1/\gamma_g<\gamma<\gamma_g$, where $\gamma_g+1/\gamma_g=\rho_g$ is the
root of~\eqref{eq:boundary}. At the boundary
\begin{equation}
 m_g=\frac{R-1}{R+1},\qquad
 R=\Bigl[\frac{\gamma_g-a}{1-a\gamma_g}\Bigr]^2 ,
\end{equation}
and, as $\gamma\to\gamma_g$, the field~\eqref{eq:field} tends to zero and
the free energy to that of the \emph{trivial state}: $y_{AB}=0$,
$x_A=y_{AA}=P_n(A\dots A)$, with zero entropy and
$\beta g=-zK/2$ for any $m$. The loop of the isotherm therefore returns to
the line $h=0$ at $\theta_g=(1\mp m_g)/2$ and continues as a flat segment
(Fig.~\ref{fig:iso}).

\paragraph{Binodal.} Coexistence is $h=0$ with $\gamma\ne1$. For the square
lattice, after the factor that vanishes on~\eqref{eq:boundary} is removed,
the condition is a quadratic equation,
\begin{equation}
 a\rho^2-(1+3a^2)\rho+a(a^2+3)=0,\qquad
 \rho_b=\frac{1+3a^2+\sqrt{(1-a^2)(1-5a^2)}}{2a},\qquad
 m_b=\frac{\gamma_b^4-1}{\gamma_b^4+1},
\label{eq:binodal}
\end{equation}
which gives $\rho_b=2$ at $a=a_c$. For the other two lattices the root of
$h(\gamma)=0$ is found numerically (a closed form for $z=6$ is given
in~\cite{VT2023meta}).

\begin{table}[t]
\centering
\caption{Critical value $\beta_cJ$ in the pair approximation (QCA), in the
ring CVM and exactly~\cite{Baxter,LukinSotnikov2024}; parameters of the
ring CVM: $a_c=e^{-2\beta_cJ}$, the value $a_g$ at which the region without
solutions appears, and $\tau_g=T_g/T_c$. Kagome and 4.8.8 lattices (two
kinds of rings, $n$ given for both): Sec.~\ref{sec:kagome}; for 4.8.8,
$a_g$ is the root of $(1/a_g-3)^2(1/a_g+3)=48$.}
\label{tab:tc}
\begin{tabular}{lcccccccc}
\toprule
lattice & $z$ & $n$ & QCA & ring CVM & exact & $a_c$ & $a_g$ & $\tau_g$\\
\midrule
honeycomb  & 3 & 6 & 0.549306 & 0.621426 & 0.658479 & 0.288560 & $1/5$ & 0.772228\\
square     & 4 & 4 & 0.346574 & 0.412258 & 0.440687 & $(5-\sqrt{17})/2$ & $1/3$ & 0.750507\\
triangular & 6 & 3 & 0.202733 & 0.255413 & 0.274653 & $3/5$ & $1/2$ & 0.736966\\
\midrule
kagome     & 4 & 3, 6 & 0.346574 & 0.438760 & 0.466566 & 0.415813 & $1/\sqrt{10}$ & 0.762204\\
4.8.8      & 3 & 4, 8 & 0.549306 & 0.657619 & 0.695074 & 0.268411 & 0.185472 & 0.780626\\
\bottomrule
\end{tabular}
\end{table}

\begin{figure}[t]
\centering
\includegraphics[width=0.95\textwidth]{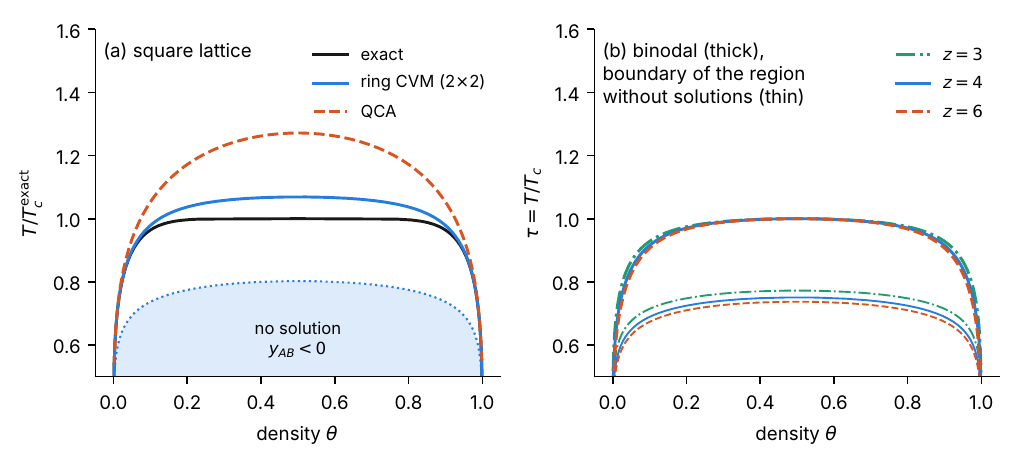}
\caption{(a) Coexistence curve of the square lattice in the pair
approximation, in the ring CVM and exactly; temperatures in units of the
exact $T_c$. Shaded: the region where the ring CVM has no solution with
positive probabilities. (b) Binodals and boundaries of the region without
solutions for the three lattices in reduced temperature.}
\label{fig:pd}
\end{figure}

\section{The loop of the isotherm}\label{sec:loop}

A convenient single number that describes the isotherm inside the binodal
is the area of its loop on one side of $\theta=1/2$,
\begin{equation}
 A(\tau)=\int_{\theta_{\rm vap}}^{1/2}\beta h\,d\theta
 =\tfrac12\bigl[\beta g(m=0)-\beta g(m_b)\bigr],\qquad g=f+hm ,
\label{eq:area}
\end{equation}
that is, one half of the free-energy excess of the state of density $1/2$
over the coexisting phases. With~\eqref{eq:free} it is explicit: above
$\tau_g$ the state $m=0$ is the solution $\gamma=1$; below $\tau_g$ it is
the trivial state, $\beta g=-zK/2$.

\begin{figure}[t]
\centering
\includegraphics[width=0.5\textwidth]{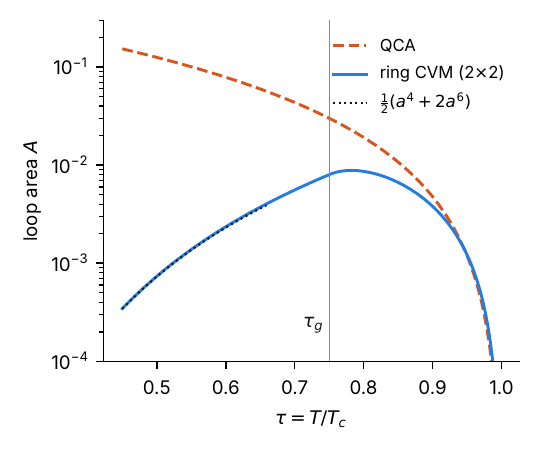}
\caption{Loop area $A(\tau)$, Eq.~\eqref{eq:area}, for the square lattice.
The vertical line marks $\tau_g$. Dotted: the low-temperature
form~\eqref{eq:series}.}
\label{fig:loop}
\end{figure}

In the pair approximation $A$ grows monotonically on cooling
(Fig.~\ref{fig:loop}, Table~\ref{tab:area}): the homogeneous state of
density $1/2$ becomes ever more unfavourable. In the ring CVM the two
curves coincide near $T_c$, but $A$ passes through a maximum at
$\tau\approx0.782$ for the square lattice, slightly above $\tau_g$, and
then decreases. The reason is the change of the nature of the intermediate
state. Below $\tau_g$ it is the trivial state, which has the energy of a
fully ordered phase and no entropy; its excess over the coexisting phases
is just the free energy of the thermal defects of the bulk phase. At low
temperatures, for the square lattice,
\begin{equation}
 2A=a^4+2a^6+\tfrac92a^8+\dots ,\qquad
 m_b=1-2a^4-8a^6-34a^8-\dots ,\qquad a=e^{-2K}.
\label{eq:series}
\end{equation}
These are the first terms of the exact low-temperature series of the
square-lattice Ising model~\cite{Domb1960}. The coefficients
in~\eqref{eq:series} were obtained by evaluating the closed form at small
$a$, not by a symbolic expansion; within the numerical resolution the next
coefficients ($12a^{10}$ and $-152a^{10}$) agree with the exact ones as well.
In
lattice-gas terms, $2A$ at low temperature is the saturated vapour pressure
in units of $kT$ per site.

The trivial state has been interpreted in~\cite{VT2023meta} as a two-phase
mixture with a vanishing boundary contribution, i.e.\ as the microscopic
counterpart of the Maxwell construction. Equation~\eqref{eq:area} adds a
quantitative remark: its free energy lies above the Maxwell line by $2A$,
which is not zero in the ring approximation but vanishes exponentially on
cooling, and at any fixed $\tau<1$ is far smaller than in the pair
approximation (by a factor of $70$ at $\tau=0.55$).

\begin{table}[t]
\centering
\caption{Square lattice: loop area $A$ in the ring CVM and in the pair
approximation, density of the coexisting vapour $\theta_{\rm vap}$ and the
density $\theta_g$ at which the solution is lost.}
\label{tab:area}
\begin{tabular}{ccccc}
\toprule
$\tau$ & $A$, ring CVM & $A$, QCA & $\theta_{\rm vap}$ & $\theta_g$\\
\midrule
0.95 & 0.00123 & 0.00120 & 0.14879 & --\\
0.90 & 0.00382 & 0.00479 & 0.08540 & --\\
0.85 & 0.00668 & 0.01078 & 0.05393 & --\\
0.80 & 0.00866 & 0.01921 & 0.03514 & --\\
0.78 & 0.00884 & 0.02327 & 0.02967 & --\\
0.75 & 0.00802 & 0.03014 & 0.02298 & 0.45295\\
0.70 & 0.00560 & 0.04365 & 0.01481 & 0.12240\\
0.65 & 0.00374 & 0.05986 & 0.00927 & 0.05136\\
0.60 & 0.00236 & 0.07885 & 0.00555 & 0.02270\\
0.55 & 0.00138 & 0.10076 & 0.00312 & 0.00991\\
\bottomrule
\end{tabular}
\end{table}

\section{Rings of two kinds: the kagome and square--octagon lattices}\label{sec:kagome}

The factorization of Sec.~\ref{sec:ring} uses only two properties of the
lattice: every bond belongs to exactly two rings, and two rings overlap at
most on a bond. Rings touching at a site do not matter: the M\"obius
coefficient of a site is $1-(\text{number of rings at the site})
+(\text{number of bonds at the site})$, and on a planar lattice these two
numbers are equal, so that the entropy keeps the form ``rings minus bonds
plus sites'' for any planar lattice. The rings, however, need not be equal.

\subsection{Two pair factors on one bond: the kagome lattice}

The kagome lattice (3.6.3.6) has $z=4$; at each site meet two triangles and
two hexagons, and each bond separates a triangle from a hexagon. The entropy
per site is
\begin{equation}
 s=\tfrac23S_3+\tfrac13S_6-2S_2+S_1 .
\end{equation}
Varying the triangle and hexagon probabilities gives two ring products of the
form~\eqref{eq:product}, $P_3\propto\prod x_t$ and $P_6\propto\prod x_h$, with
two matrices of pair factors: $X_t$ on the triangle side of the bond and $X_h$
on the hexagon side. Only their element-wise product is fixed by the pair
probability,
\begin{equation}
 x_t(\sigma,\sigma')\,x_h(\sigma,\sigma')\propto
 y_{\sigma\sigma'}e^{K\sigma\sigma'}\bigl[x_\sigma x_{\sigma'}
 e^{-\beta h(\sigma+\sigma')}\bigr]^{-1/z};
\end{equation}
Eq.~\eqref{eq:pairfactor} is the special case of equal sides. With
$\tX_t=\bigl(\begin{smallmatrix}p_t&1\\1&q_t\end{smallmatrix}\bigr)$,
$\tX_h=\bigl(\begin{smallmatrix}p_h&1\\1&q_h\end{smallmatrix}\bigr)$ and
$\gamma$ defined by~\eqref{eq:gamma} with $z=4$, the pair probabilities are
\begin{equation}
 y_{AB}=\frac1W,\quad y_{AA}=\frac{a\gamma\,p_tp_h}{W},\quad
 y_{BB}=\frac{a\,q_tq_h}{\gamma W},\quad
 W=2+a\gamma\,p_tp_h+\frac a\gamma\,q_tq_h ,
\end{equation}
and Eqs.~\eqref{eq:field} for $x_A$, $m$ and $\beta h$ hold unchanged. Each
ring is still a periodic chain, and the Cayley--Hamilton step that
led to~\eqref{eq:kappa} applies to each of them separately:
\begin{equation}
 p_t-a\gamma\,p_h=q_t-\frac a\gamma\,q_h=\kappa_t,\qquad
 p_h-a\gamma\,p_t=q_h-\frac a\gamma\,q_t=\kappa_h,
\label{eq:kagome}
\end{equation}
with $\kappa_t=D_t/T_t$ for the triangle and $\kappa_h=D_hU_4/U_5$ for the
hexagon, in the notation of Sec.~\ref{sec:ring}. For given $\kappa_t$,
$\kappa_h$ the system~\eqref{eq:kagome} is linear,
\begin{equation}
 p_{t,h}=\frac{\kappa_{t,h}+a\gamma\,\kappa_{h,t}}{1-a^2\gamma^2},\qquad
 q_{t,h}=\frac{\kappa_{t,h}+(a/\gamma)\,\kappa_{h,t}}{1-a^2/\gamma^2},
\end{equation}
and for $\kappa_t=\kappa_h$ it reduces to~\eqref{eq:pq}. What remains are
two scalar equations, the definitions of $\kappa_t$ and $\kappa_h$, for two
unknowns. We did not look for their closed form; they are solved by Newton's
method, and an isotherm of $1000$ points takes $0.2$~s. A direct constrained
minimization of the functional over the $8$ triangle and $64$ hexagon
probabilities with a common pair marginal, which does not use the
factorization, reproduces the free energy to $10^{-9}$ and the magnetization
to $2\times10^{-5}$.

\subsection{Kagome: critical point and the region without solutions}

The critical point is $a_c=0.415813$, $\beta_cJ=0.438760$. The exact value
for the kagome lattice is $\beta_cJ=\tfrac14\ln(3+2\sqrt3)=0.466566$
(see, e.g.,~\cite{LukinSotnikov2024}). The ring approximation overestimates
$T_c$ by $6.3\%$, the pair approximation ($\beta_cJ=\tfrac12\ln2$, the same
as for the square lattice) by $35\%$.

The boundary of the region without solutions follows from the same argument
as on the regular lattices. On the line $\gamma=1$ the solution is lost when
the diagonal factors grow without bound. For a ring of $n$ sites
$U_k\simeq k\,p^{k-1}$ at large $p=q$, so that
$\kappa\simeq\frac{n-2}{n-1}\,p$. For a regular lattice~\eqref{eq:kappa}
then gives $p(1-a)=\frac{n-2}{n-1}p$, i.e.
\begin{equation}
 a_g=\frac1{n-1},
\end{equation}
which reproduces the values $1/5$, $1/3$, $1/2$ of Table~\ref{tab:tc}. For
the kagome lattice~\eqref{eq:kagome} gives $p_t/2=a\,p_h$ and $p_h/5=a\,p_t$,
hence
\begin{equation}
 a_g^2=\frac1{(3-1)(6-1)},\qquad a_g=\frac1{\sqrt{10}}=0.316228,\qquad
 \tau_g=\frac{\ln a_c}{\ln a_g}=0.7622 .
\end{equation}
The numerical solution confirms this: on the line $\gamma=1$, $y_{AB}$
falls to $4\times10^{-4}$ at $a=0.3165$. The region without solutions is
therefore not a property of a particular ring; it appears at about the same
reduced temperature, $\tau_g=0.74$--$0.77$, for all four lattices.

\subsection{The square--octagon lattice}\label{sec:488}

The lattice 4.8.8 ($z=3$) has two kinds of bonds: the side of a square, $s$,
which separates a square from an octagon, and the bond between two
octagons, $o$. Per site there are a quarter of a square, a quarter of an
octagon, one $s$ bond and one half of an $o$ bond, and the entropy per site is
\begin{equation}
 s=\tfrac14S_4+\tfrac14S_8-S_2^{(s)}-\tfrac12S_2^{(o)}+S_1 .
\label{eq:s488}
\end{equation}
We allow different couplings, $a_1=e^{-2\beta J_1}$ on the $s$ bonds and
$a_2=e^{-2\beta J_2}$ on the $o$ bonds. There are three matrices of pair
factors: $X_s$ and $X_a$ on the square and the octagon side of an $s$ bond,
and $X_o$ on an $o$ bond, whose two sides are equivalent. The square is a
chain of four $X_s$, $P_4\propto\prod X_s$; on the octagon the two kinds of
bonds alternate, $P_8\propto X_aX_oX_aX_o\cdots$, normalized by
$\tr(X_aX_o)^4$. In the notation of Sec.~\ref{sec:ring}, with all matrices
normalized to the $AB$ element,
\begin{equation}
 \frac{y^{(s)}_{AA}}{y^{(s)}_{AB}}=a_1\gamma\,p_sp_a,\quad
 \frac{y^{(s)}_{BB}}{y^{(s)}_{AB}}=\frac{a_1}{\gamma}\,q_sq_a,\qquad
 \frac{y^{(o)}_{AA}}{y^{(o)}_{AB}}=a_2\gamma_o\,p_o^2,\quad
 \frac{y^{(o)}_{BB}}{y^{(o)}_{AB}}=\frac{a_2}{\gamma_o}\,q_o^2 ,
\end{equation}
and $\beta h=\frac12\ln(x_A/x_B)-\ln\gamma-\frac12\ln\gamma_o$. The second
site parameter $\gamma_o$ is not an extra unknown: the transformation
$X_a\to DX_aD$, $X_o\to D^{-1}X_oD^{-1}$ with a diagonal $D$ does not change
$P_8$, because every site of the octagon touches one bond of each kind; it
only shifts $\gamma$ and $\gamma_o$ against each other and leaves $h$
unchanged. We fix this freedom by $\gamma_o=1$.

The square is solved by the Cayley--Hamilton step of Sec.~\ref{sec:ring}:
\begin{equation}
 p_s-a_1\gamma\,p_a=q_s-\frac{a_1}{\gamma}\,q_a=\kappa_s,\qquad
 \kappa_s=\frac{D_sT_s}{T_s^2-D_s}.
\label{eq:488sq}
\end{equation}
The octagon gives four more equations,
\begin{equation}
 \begin{gathered}
 (C_a)_{AA}=a_1\gamma\,p_s\,(C_a)_{AB},\qquad
 (C_a)_{BB}=\frac{a_1}{\gamma}\,q_s\,(C_a)_{AB},\\
 (C_o)_{AA}=a_2\,p_o\,(C_o)_{AB},\qquad
 (C_o)_{BB}=a_2\,q_o\,(C_o)_{AB},
 \end{gathered}
\label{eq:488oct}
\end{equation}
where $C_a=X_o(X_aX_o)^3$ and $C_o=X_a(X_oX_a)^3$ are the products of the
seven remaining factors of the octagon. Equations~\eqref{eq:488sq}
and~\eqref{eq:488oct} are six polynomial equations for the six diagonal
factors $p_s,q_s,p_a,q_a,p_o,q_o$ at given $a_1$, $a_2$ and $\gamma$. We did
not look for a closed form; Newton's method solves them in about a
millisecond per point. A direct constrained minimization of the functional
over the $16$ square and $256$ octagon probabilities, which does not use the
factorization, reproduces the free energy to $10^{-10}$ and the
magnetization to $10^{-6}$ at four points with $a_1\ne a_2$ and $h\ne0$.

For the isotropic lattice the critical point is $a_c=0.268411$,
$\beta_cJ=0.657619$, against the exact
$\beta_cJ=\frac12\ln\bigl[1+\frac{\sqrt2}2+\frac12\sqrt{10+8\sqrt2}\,\bigr]
=0.695074$~\cite{LukinSotnikov2024}: $T_c$ is overestimated by $5.7\%$,
against $26.5\%$ in the pair approximation ($\beta_cJ=\operatorname{artanh}
\frac12$, as for the honeycomb lattice). The boundary of the region without
solutions follows from the large-$p$ limit as before. The ratio
$C_{AA}/C_{AB}$ of a product of matrices with large diagonals is the
inverse of the sum of their inverse diagonals, so that on the line
$\gamma=1$ the equations become $p_s=3a\,p_a$, $4p_o/p_a+3=1/a$ and
$4p_a/p_o+3=1/(3a^2)$. Eliminating $p_o/p_a$,
\begin{equation}
 (u-3)^2(u+3)=48,\qquad u=\frac1{a_g},\qquad a_g=0.18547,\qquad
 \tau_g=0.781 ,
\end{equation}
in agreement with the numerical loss of the symmetric solution between
$a=0.1850$ and $0.1855$.

\subsection{The general planar lattice}

The two examples suggest the general rule for a planar lattice in which
every bond is shared by two faces: each face is a periodic chain with a
product of $2\times2$ matrices around it; each pair (bond, side) carries its
own matrix; the matrices on the two sides of a bond have a fixed
element-wise product; the number of unknowns is twice the number of
inequivalent pairs (bond, side): two for the regular lattices, four for the
kagome lattice, six for the 4.8.8 lattice. In the language of belief
propagation this is message passing on the dual lattice, whose sites are the
faces. The region without solutions appears on all five lattices at about
the same reduced temperature, $\tau_g=0.74$--$0.78$.

\section{Polyhedral clusters in three dimensions}\label{sec:3d}

The factorization of the basic cluster into factors of its subclusters
carries over to three dimensions~\cite{cvmcube}. For a basic cluster $C$ whose
subclusters of each type are equivalent under its symmetry, the stationary
probability is
\begin{equation}
 P_C(\sigma)=\frac1Z\,e^{-\beta E_C(\sigma)}\prod_t\prod_{\rm copies}
 P_t(\sigma_{\rm copy})^{e_t},
\end{equation}
where the exponents $e_t$ follow from the M\"obius coefficients of the faces,
bonds and sites; for the planar rings this is~\eqref{eq:product}. The
unknowns are the classes of the largest proper subcluster, and the equations
state that the marginal of $P_C$ reproduces them.

For the $2\times2\times2$ cube on the simple cubic lattice the largest
subcluster is the square face: six symmetry classes in a field, four in zero
field, instead of the $2^8=256$ cube probabilities. The equations are solved
by Newton's method in tens of milliseconds; a closed form was not sought,
since the face factors couple four spins and the $2\times2$ transfer matrix
of the ring has no direct analogue. For the tetrahedron on the fcc lattice
only pair factors remain, as for the triangle, and the problem is two
polynomial equations for two unknowns. The adamantane cage on the diamond
lattice, the three-dimensional partner of the honeycomb lattice, has two
kinds of sites; there the product form has to be completed by one Lagrange
multiplier on its hexagonal faces~\cite{cvmcube}. The low-temperature series
of the cube approximation coincides with the exact series of the simple
cubic lattice through the order $e^{-56J/kT}$, just as the plaquette
reproduces the square-lattice series (Sec.~\ref{sec:loop}).

Table~\ref{tab:all} collects the critical temperatures. On all eight
lattices the smallest closed cluster reduces the error of the pair
approximation by a factor of three to six, while its cost remains a few
equations.

\begin{table}[t]
\centering
\caption{Critical temperatures $kT_c/J$ in the pair approximation, with the
smallest closed cluster, and exact or best estimates; relative errors.
Planar lattices: this paper; three-dimensional lattices:~\cite{cvmcube}, best
estimates from~\cite{FXL2018,Yu2015,LMR2009}.}
\label{tab:all}
\small
\begin{tabular}{llcrrrrr}
\toprule
lattice & basic cluster & $z$ & pair & cluster & best & err.\ cl. & err.\ pair\\
\midrule
honeycomb    & hexagon        & 3 & 1.8205 & 1.6092 & 1.5187 & 6.0\% & 19.9\%\\
square       & $2\times2$     & 4 & 2.8854 & 2.4257 & 2.2692 & 6.9\% & 27.2\%\\
triangular   & triangle       & 6 & 4.9326 & 3.9152 & 3.6410 & 7.5\% & 35.5\%\\
kagome       & triangle, hexagon & 4 & 2.8854 & 2.2792 & 2.1433 & 6.3\% & 34.6\%\\
4.8.8        & square, octagon & 3 & 1.8205 & 1.5206 & 1.4387 & 5.7\% & 26.5\%\\
\midrule
diamond      & adamantane cage & 4 & 2.8854 & 2.7337 & 2.7043 & 1.1\% & 6.7\%\\
simple cubic & $2\times2\times2$ cube & 6 & 4.9326 & 4.5810 & 4.5115 & 1.5\% & 9.3\%\\
fcc          & tetrahedron    & 12 & 10.9696 & 10.0254 & 9.7971 & 2.3\% & 12.0\%\\
\bottomrule
\end{tabular}
\end{table}

\section{Relation to belief propagation and tensor networks}

The stationary points of the CVM functional are the fixed points of
generalized belief propagation with the same choice of
regions~\cite{Yedidia2005,Pelizzola2005}. The approximation studied here
corresponds to taking the elementary loops of the lattice as the largest
regions, with bonds and sites as their intersections. Three statements of
the preceding sections can be read in that language.

First, the region belief has the form~\eqref{eq:product}: a periodic matrix
product of bond dimension two. The messages need not be iterated; the fixed
point is given by~\eqref{eq:kappa}--\eqref{eq:k6}, and the free energy
by~\eqref{eq:fZ}, the logarithm of a trace of a transfer matrix around the
loop.

Second, the fixed point is not unique inside the binodal, and for
$\tau<\tau_g$ there is a range of magnetizations in which no fixed point
with strictly positive beliefs exists; the only stationary point there lies
on the boundary of the domain of probabilities ($y_{AB}=0$). An iterative
solver run at fixed magnetization in this range cannot converge to an
interior point, whatever its damping; Eq.~\eqref{eq:boundary} tells where
this happens. Numerical work with larger rectangular
clusters~\cite{VT2023meta} shows that the region grows with the cluster and
that $\tau_g$ approaches $1$, so the effect is not a peculiarity of the
smallest loop.

Third, the loop area~\eqref{eq:area} measures how far the loop-level
approximation is from the convex exact free energy, and~\eqref{eq:series}
shows that at low temperature the remaining error is that of the defect
gas.

It is instructive to compare with the recent application of GBP to
tensor networks~\cite{Tindall2026}. There the fixed-point equations for
plaquette regions are solved numerically, by damped iteration of the
messages, and the authors report parameter ranges in which the iterations
do not converge. Analytical results are obtained there in special cases;
for plaquette regions on the fully frustrated square-lattice Ising model
the fixed point is given by an implicit equation in one variable. The
ferromagnetic Ising model in a field on the square, triangular and
honeycomb lattices is not treated in~\cite{Tindall2026}. For this model
the present paper gives the plaquette-level fixed point algebraically, as a
function of one parameter, for any field and temperature, together with the
algebraic boundary~\eqref{eq:boundary} of the domain where it exists.

The practical conclusion for this audience is the same as for the lattice
models above: the elementary loop, not the bond, is the natural baseline
region. On the five planar lattices it costs one to six polynomial equations
and reduces the error of the critical temperature by a factor of $3$ to
$5.5$ with respect to the Bethe level (Table~\ref{tab:all}); a comparison with tensor-network loop
corrections for larger clusters is given in~\cite{VotyakovBulk}.

We do not attempt here a quantitative comparison with the tensor-network
schemes of~\cite{AlkabetzArad2021,Evenbly2024,Tindall2026}; the classical
Ising partition function on the three lattices is offered as a test case in
which every quantity of the loop-level fixed point can be written down.

\section{Code}\label{sec:code}

The Python package \texttt{cvm\_plaquette}\footnote{Repository:
\url{https://github.com/karaul/cvm-plaquette}, archived at
\href{https://doi.org/10.5281/zenodo.25098863}{doi:10.5281/zenodo.25098863}.
MIT licence. Dependencies: \texttt{numpy}, \texttt{scipy};
\texttt{matplotlib} for the figures.}
implements Eqs.~\eqref{eq:kappa}--\eqref{eq:binodal} and~\eqref{eq:area} for
$z=3,4,6$, the pair approximation for comparison, and the exact spontaneous
magnetizations. The pair approximation is also available from the ring
routine itself, as the limit~\eqref{eq:vqca} of an infinitely long ring;
the tests check that it coincides with the independent implementation. A whole isotherm of 2000 points takes about $0.2$~ms, a
binodal of 1000 temperatures about $50$~ms on a laptop; the script
\texttt{scripts/make\_figures.py} regenerates
Figs.~\ref{fig:iso}--\ref{fig:loop} in a few seconds.

The formulas are verified independently of their derivation. A separate
module builds the functional~\eqref{eq:functional} directly from the $2^n$
ring probabilities, with no reference to the factorization. The tests check
that (i) the closed-form ring probabilities~\eqref{eq:product} make the
numerical gradient of this functional vanish to $10^{-8}$, for all three
lattices and on stable and metastable branches; (ii) a direct numerical
minimization reproduces the free energy to $10^{-8}$; (iii) the critical
and degeneracy temperatures of Table~\ref{tab:tc} agree with the published
values~\cite{VT2023alg,VT2023meta}; (iv) the series~\eqref{eq:series} is
reproduced; (v) the limit of Sec.~\ref{sec:qca} reproduces the field, the
pair probabilities and the free energy of the pair approximation to
$10^{-12}$.

The kagome solver of Sec.~\ref{sec:kagome} is the module
\texttt{cvm\_plaquette.kagome}; its test compares it with the direct
constrained minimization over the triangle and hexagon probabilities and
checks $a_c$ and $a_g=1/\sqrt{10}$. The module \texttt{cvm\_plaquette.square\_octagon} does the same
for the 4.8.8 lattice of Sec.~\ref{sec:488}, with the direct minimization
over the $16+256$ ring probabilities and the values of $a_c$ and $a_g$. The three-dimensional clusters of
Sec.~\ref{sec:3d} are implemented in the separate package
\texttt{cvm\_cube}~\cite{cvmcube} (\url{https://github.com/karaul/cvm-cube}), which also reproduces the planar
values of Table~\ref{tab:tc}.

The author will gladly explain any detail of the derivation or of the code
in private correspondence.

\section{Conclusion}

With the elementary ring as the basic cluster, the cluster variation method
for the planar Ising model reduces to a $2\times2$ transfer matrix around
the ring and is solved explicitly for the honeycomb, square and triangular
lattices. The solution exhibits, in closed form, a feature absent from the
mean-field and pair approximations: a region inside the binodal without
solutions, where the isotherm is replaced by a flat segment whose free
energy exceeds the coexistence value only by the free energy of the defects
of the bulk phase. The loop area of the isotherm, which grows without bound
in the pair approximation, is thereby bounded and has a maximum near the
temperature at which this region appears. The interface between the
coexisting phases, for which this quantity plays the role of a barrier, is
the subject of a separate paper of this series.

The construction is not limited to the regular planar lattices. On the
kagome and square--octagon lattices a bond carries two pair factors, one for
each adjacent ring, and the problem reduces to two and six polynomial
equations; in three dimensions the
cube, the tetrahedron and the adamantane cage reduce to a few equations for
the classes of their faces or bonds. What unites all these cases is not a
closed form but the balance of cost and gain: the work is close to that of
the pair approximation, and the error is three to six times smaller
(Table~\ref{tab:all}). Wherever the pair or Bethe approximation is used
today as a cheap closed-form tool, the smallest closed cluster can be used
in its place.

\end{document}